\documentclass[12pt,a4paper]{article}

\usepackage{amsmath,amssymb,amsfonts}
\usepackage{graphicx}
\usepackage[a4paper,margin=23mm]{geometry}
\usepackage{float}
\usepackage{placeins}
\usepackage{cite}
\usepackage{setspace}
\usepackage{booktabs}
\usepackage{siunitx}
\usepackage{xcolor}
\usepackage{hyperref}

\hypersetup{
    colorlinks=true,
    linkcolor=blue!60!black,
    citecolor=blue!60!black,
    urlcolor=blue!60!black
}

\begin{document}
\raggedbottom

\title{Electrical and Coherent Optical Control of Dispersive Index Enhancement in Infrared Graphene Nanoellipses}

\author{Elif Ozturk$^{1,2}$, Mehmet Emre Tasgin$^{1}$ and Ramazan Sahin$^{3,4,*}$}
\date{}
\maketitle
\begin{center}
\small
$^1$ Institute of Nuclear Sciences, Hacettepe University, 06800 Ankara, T{"u}rkiye\\
$^2$ Department of Nanotechnology and Nanomedicine, Graduate School of Science and Engineering, Hacettepe University, 06800 Ankara, T{"u}rkiye\\
$^3$ Department of Astronomy and Space Sciences, Atat\"urk University, Faculty of Science, Erzurum 25050, T{"u}rkiye\\
$^4$ Türkiye National Observatories, DAG, Erzurum 25025, Türkiye\\[4pt]
$^*$ Corresponding author: \href{mailto:rsahin@itu.edu.tr}{rsahin@itu.edu.tr}
\end{center}

\begin{abstract}
Electrical gating shifts graphene plasmon resonances, while coherent excitation controls the optical response at a given frequency. We investigate orthogonal monolayer graphene nanoellipses on $\mathrm{SiO}_2$ using three-dimensional finite-difference time-domain (FDTD) simulations and a driven coupled-oscillator framework. For an isolated supported ellipse, tuning the chemical potential from $0.10$ to $0.50~\mathrm{eV}$ shifts the localized plasmon resonance across $106.8~\mathrm{THz}$ ($86.0$--$192.9~\mathrm{THz}$), with $\lambda_{\mathrm{LSPR}}\sqrt{\mu_c}=1099.4\pm2.6~\mathrm{nm\cdot eV^{1/2}}$. This is more than twice the $48.6~\mathrm{THz}$ geometric tuning range of a freestanding reference. In the coupled dimer, increasing the control-to-probe amplitude ratio from $1$ to $100$ increases the maximum real part of the hotspot-derived index proxy by $7.14\times$ over the sampled band, reaching $148.11$ at $2425.5~\mathrm{nm}$ ($123.6~\mathrm{THz}$). Phase modulation at a fixed amplitude ratio of $50$ shifts the index-proxy dip by $20.7~\mathrm{nm}$ ($1.05~\mathrm{THz}$) while the real hotspot-field trough magnitude varies by only $10.9\%$. Interference between direct and cross-polarized excitation accounts for the nearly linear field scaling and the changes in spectral weight. We examine the implications of this local response for infrared dispersion control, distinguishing it from material absorption and propagation eigenmodes.
\end{abstract}


\section{Introduction}
\label{sec:intro}

Control of the complex refractive index in nanostructures is important for all-optical switching, phase modulation, infrared sensing, and reconfigurable metasurfaces~\cite{schuller2010,giannini2011,meinzer2014,kuznetsov2024}. In conventional optical materials and metal--dielectric composites, however, a large resonant refractive-index variation is often accompanied by absorption, with the dispersive and absorptive parts linked by causality, which limits device performance in the vicinity of a resonance~\cite{fleischhauer1992,schuller2010}. In quantum optics, Scully showed that atomic coherence can lift this trade-off through the \emph{enhancement of the index of refraction} (EIR), yielding an elevated real refractive index accompanied by vanishing absorption~\cite{scully1991,fleischhauer1992}. Closely related to electromagnetically induced transparency and its classical plasmonic and coupled-oscillator analogs~\cite{panahpour2019,zhang2019}, EIR operates at a point of maximal dispersive susceptibility rather than at zero susceptibility, which makes it particularly attractive for index engineering and dispersion control.

Panahpour \emph{et al.} introduced a classical plasmonic analog based on orthogonally arranged metallic nanoantennas driven by two phase-locked coherent beams~\cite{panahpour2019}. Coherent two-beam interference in coupled plasmonic resonators and metadevices~\cite{davis2014,fang2015} has since enabled all-optical switching based on plasmon-induced EIR~\cite{dhama2022}, actively tunable photonic-crystal switches~\cite{yce2021}, tunable Cherenkov-radiation-based detection~\cite{gnay2020}, coupled linear and nonlinear refractive-index control~\cite{ozturk2026}, and phase-modulated tuning of epsilon-near-zero (ENZ) resonances~\cite{ozturk2026a}, the latter connecting the EIR mechanism to the broader field of near-zero-index photonics~\cite{liberal2017,niu2018,reshef2019}. The use of Au and Ag imposes two practical constraints: (i) their carrier density is essentially fixed by the material composition, such that the operating wavelength is largely determined by the fabricated geometry; and (ii) their intrinsic Ohmic losses and weakening field confinement degrade dispersion engineering and near-zero-index performance in the near- and mid-infrared regimes~\cite{schuller2010,giannini2011,liberal2017}.

Graphene is of interest for infrared and terahertz plasmonics because of its linear Dirac band dispersion, strong subwavelength field confinement, relatively long plasmon lifetimes, and continuous electrical tunability of the Fermi level (chemical potential $\mu_c$) via an external gate voltage~\cite{geim2009,bonaccorso2010,vakil2011,koppens2011,grigorenko2012,low2014,garciadeabajo2014}. Its intraband optical response in the doped regime is well described by the Kubo and Falkovsky conductivity models~\cite{falkovsky2007,falkovsky2007a,hanson2008}. Gate-tunable graphene plasmons have been directly visualized by infrared nano-imaging~\cite{fei2012,chen2012} and exploited in tunable terahertz metamaterials~\cite{ju2011,lee2012,lee2013}, graphene/insulator infrared devices~\cite{yan2012}, mid-infrared nanoresonators~\cite{brar2013,yan2013}, perfect absorbers based on patterned graphene~\cite{thongrattanasiri2012}, electrically controlled hybrid plasmonic resonators~\cite{kim2012}, and mid-infrared biosensing~\cite{rodrigo2015}. Silicon dioxide ($\mathrm{SiO}_2$) serves as the standard insulating gate dielectric on doped silicon wafers for electrostatic back-gating of graphene, enabling CMOS-compatible electro-optic modulators and resonators~\cite{liu2011}. Whereas noble-metal dimers require geometric redesign to shift their operating band, a graphene-based coupled nanoellipse platform on $\mathrm{SiO}_2$ can combine coarse electrical band selection (via $\mu_c$) with fast all-optical coherent control of the conditional index response (via $E_x/E_y$) and of its fine spectral position (via $\phi$).

In this work, we investigate electrically and coherently tunable EIR in a coupled pair of orthogonal monolayer graphene nanoellipses on a $\mathrm{SiO}_2$ substrate operating in the short-wave to mid-infrared regime ($\sim 1.5\text{--}3.5~\mu\mathrm{m}$). Using full-wave 3D FDTD simulations interpreted with a driven--dissipative coupled-oscillator model~\cite{panahpour2019,ozturk2026,ozturk2026a}, we examine how the chemical potential $\mu_c$ selects the plasmon resonance band. Within that band, the control-to-probe amplitude ratio $E_x/E_y$ determines the magnitude of the index proxy at an essentially fixed wavelength. The relative phase $\phi$ adjusts the spectral features of the index and susceptibility proxies and their dispersion~\cite{zhang2019}. We also vary the major semi-axis $r_2$ of a freestanding reference resonator to establish a geometric tuning range for comparison. From the complex local fields we calculate conditional index and susceptibility proxies and their spectral derivatives. Section~\ref{sec:model} defines these local response quantities and their relation to dispersion.

\section{Physical System and Theoretical Model}
\label{sec:model}

\begin{figure}[htbp]
    \centering
    \includegraphics[width=0.86\textwidth]{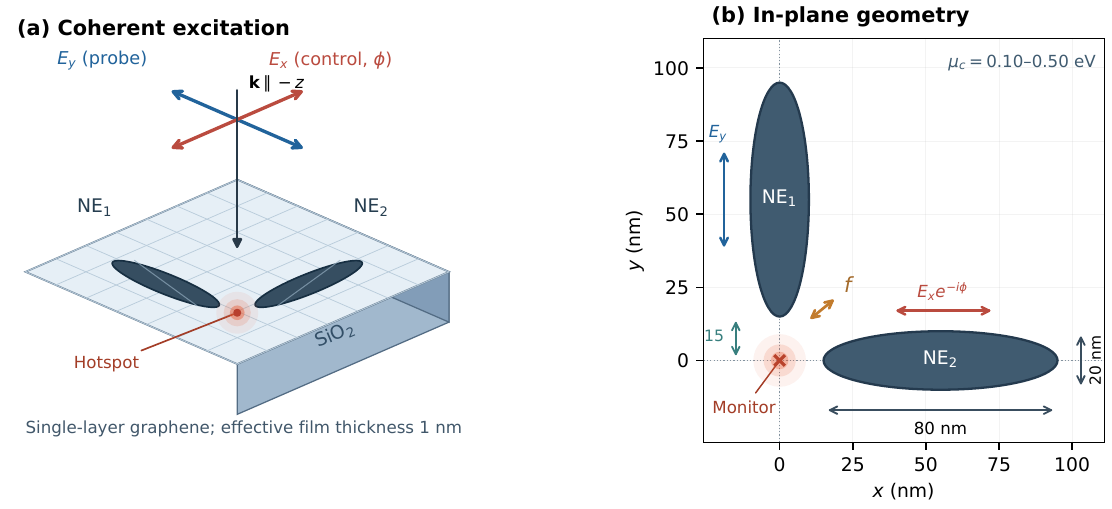}
    \caption{(a) Schematic representation of the coupled L-shaped graphene nanoellipse dimer ($\mathrm{NE}_1$ and $\mathrm{NE}_2$) resting on a silicon dioxide ($\mathrm{SiO}_2$) substrate with electrical tuning represented through the prescribed graphene chemical potential $\mu_c$; gates and contacts are not included in the optical calculation. Orthogonal $y$-polarized probe ($\mathbf{E}_y$) and $x$-polarized control ($\mathbf{E}_x$, relative phase $\phi$) plane waves propagate along $-z$. (b) Top-down ($x$--$y$) layout showing the nanoellipse dimensions ($2r_1 = 20~\mathrm{nm}$, $2r_2 = 80~\mathrm{nm}$, $\mu_c = 0.10\text{--}0.50~\mathrm{eV}$), tip-to-origin spacing $d = 15~\mathrm{nm}$, coupled dipolar modes ($\alpha$ in $\mathrm{NE}_1$, $\beta$ in $\mathrm{NE}_2$) with coupling strength $f$, and the central hotspot where the time monitor records the probe field response.}
    \label{fig:schematic}
\end{figure}

The graphene dimer is shown in Fig.~\ref{fig:schematic}. Two identical monolayer graphene nanoellipses with minor semi-axis $r_1 = 10~\mathrm{nm}$ and major semi-axis $r_2 = 40~\mathrm{nm}$ (model effective thickness $\Delta = 1~\mathrm{nm}$) are arranged orthogonally in an L-shaped coupled dimer supported on a silicon dioxide ($\mathrm{SiO}_2$) substrate. Each nanoellipse tip is placed at a spacing $d_{\mathrm{gap}} = 15~\mathrm{nm}$ from the coordinate origin, forming a strongly localized near-field plasmonic hotspot at the junction.

Under normal-incidence ($-z$) illumination, the $y$-aligned nanoellipse ($\mathrm{NE}_1$, bosonic mode $\hat{a}$) is excited by a weak $y$-polarized probe field $E_y e^{-i\omega t}$, while the $x$-aligned nanoellipse ($\mathrm{NE}_2$, bosonic mode $\hat{b}$) is driven by an $x$-polarized control field $E_x e^{-i(\omega t + \phi)}$ carrying a relative phase $\phi$. In the longitudinal-mode approximation, the $x$-polarized control primarily excites $\mathrm{NE}_2$ rather than $\mathrm{NE}_1$; coherent energy exchange is mediated via near-field dipole--dipole coupling with interaction rate $f$ concentrated at the corner hotspot~\cite{panahpour2019,ozturk2026,ozturk2026a}.

Following the coupled QHO formalism established in Refs.~\cite{ozturk2026,ozturk2026a}, the linear interaction Hamiltonian of the orthogonal dimer is written as
\begin{align}
    \hat{\mathcal{H}}_l &= \hbar\omega_a \hat{a}^\dagger \hat{a} + \hbar\omega_b \hat{b}^\dagger \hat{b}
    + \hbar f\left(\hat{a}^\dagger \hat{b} + \hat{b}^\dagger \hat{a}\right) \nonumber \\
    &\quad + \left[i\hbar\left(E_y e^{-i\omega t}\hat{a}^\dagger + E_x e^{-i(\omega t + \phi)}\hat{b}^\dagger\right)+\mathrm{H.c.}\right],
    \label{eq:hamiltonian}
\end{align}
Here $f$ is chosen real by the modal phase convention, and $E_j$ in the oscillator equations denotes a drive rate proportional to the incident electric field (equal drive conversion factors are assumed in Eq.~\eqref{eq:chi}). The frequencies $\omega_a$ and $\omega_b$ denote the LSPR frequencies of $\mathrm{NE}_1$ and $\mathrm{NE}_2$, which scale electrically with the graphene chemical potential as $\omega_{a,b}(\mu_c) \propto \sqrt{\mu_c}$~\cite{koppens2011,low2014}. Evaluating the Heisenberg equations of motion with modal damping rates $\gamma_a$ and $\gamma_b$ and substituting steady-state expectation values $\langle\hat{a}(t)\rangle = \alpha e^{-i\omega t}$ and $\langle\hat{b}(t)\rangle = \beta e^{-i\omega t}$ yields the coupled probe plasmon amplitude~\cite{ozturk2026,ozturk2026a}:
\begin{equation}
    \alpha(\omega) = \frac{\delta_b(\omega)\,E_y - i f E_x e^{-i\phi}}{\delta_a(\omega)\delta_b(\omega) + |f|^2},
    \label{eq:alpha}
\end{equation}
where $\delta_j(\omega) = i(\omega_j - \omega) + \gamma_j$ ($j \in \{a,b\}$) are the complex detunings. The effective linear susceptibility experienced by the $y$-polarized probe field is proportional to the normalized polarization response, $\chi_{\mathrm{eff}}(\omega) \propto \alpha(\omega)/E_y$:
\begin{equation}
    \chi_{\mathrm{eff}}(\omega) = \kappa\,\frac{\delta_b(\omega) - i f\left(E_x / E_y\right) e^{-i\phi}}{\delta_a(\omega)\delta_b(\omega) + |f|^2},
    \label{eq:chi}
\end{equation}
where $\kappa$ converts the drive-normalized oscillator amplitude to a dimensionless susceptibility and has units of angular frequency. We use the oscillator model to explain the interference mechanism, without fitting this factor to the FDTD spectra or assigning an absolute material index to the hotspot field.

Writing Eq.~\eqref{eq:chi} as $\chi_{yy}+R e^{-i\phi}\chi_{yx}$, with $R=E_x/E_y$, separates the direct and cross-polarized responses. At a fixed frequency, varying $\phi$ traces a circle of radius $R|\chi_{yx}|$ centered at $\chi_{yy}$. A real-axis crossing exists if $R|\chi_{yx}|\geq |\mathrm{Im}\,\chi_{yy}|$. The larger real-axis crossing is
\begin{equation}
\mathrm{Re}\,\chi_{yy}+\sqrt{R^2|\chi_{yx}|^2-(\mathrm{Im}\,\chi_{yy})^2}.
\end{equation}
This real-axis crossing gives the phase-selective EIR condition. The poles, however, are roots of $\delta_a\delta_b+|f|^2=0$ and do not depend on $R$ or $\phi$. Thus coherent excitation redistributes the spectral weight of fixed modes, whereas electrical tuning can move the modes themselves. The differential probe response at fixed control field is therefore $\chi_{yy}$; the conditional sum describes joint variation of the two coherent drives.

When $E_x/E_y \gg 1$, the coherent cross-coupling term dominates the numerator of Eq.~\eqref{eq:chi}, scaling $|\chi_{\mathrm{eff}}(\omega)|$ linearly with $E_x/E_y$ without altering the incident probe source. The real index proxy therefore scales approximately as $\sqrt{E_x/E_y}$ at fixed resonance frequency, while interference can cancel the imaginary part of the conditional response~\cite{panahpour2019,dhama2022,ozturk2026}.

Adjusting the relative phase $\phi$ rotates the complex interference term $-i f (E_x/E_y) e^{-i\phi}$ in the Argand plane, mixing dispersive ($\mathrm{Re}\,\chi_{\mathrm{eff}}$) and absorptive ($\mathrm{Im}\,\chi_{\mathrm{eff}}$) quadratures to continuously steer the spectral position of the index-proxy dip, susceptibility zero crossings, and imaginary-response zero~\cite{ozturk2026a}.

Because $\omega_{a,b}(\mu_c) \propto \sqrt{\mu_c}$ in the intraband scaling regime and the material scattering rate $\tau^{-1}\propto\mu_c^{-1}$ at fixed mobility, electrostatic gating across the $\mathrm{SiO}_2$ dielectric layer shifts the operating infrared band prior to or alongside coherent optical modulation~\cite{ju2011,fei2012,chen2012,yan2012}.

\subsection{Power balance} The steady-state oscillator equations imply, in drive-rate units,
\begin{align}
2\gamma_a|\alpha|^2+2\gamma_b|\beta|^2
&=2\mathrm{Re}(E_y\alpha^*)\nonumber\\
&\quad+2\mathrm{Re}(E_x e^{-i\phi}\beta^*).
\end{align}
The coherent exchange terms cancel in the summed excitation-rate equations (multiplication by $\hbar\omega$ gives the corresponding carrier-frequency power scale). The time-averaged Joule loss of a local graphene sheet is
\begin{equation}
P_{\rm abs}=\tfrac12\int_S\mathrm{Re}(\sigma)|\mathbf E_\parallel|^2\,dS .
\end{equation}
For passive graphene this integral is nonnegative, even when the imaginary part of the conditional probe response vanishes. The total incident power includes both polarizations; for identical illumination impedances the control-to-probe power ratio is $R^2$. The power transferred to the probe channel must therefore be assessed against the combined incident power.

\subsection{Local response and dispersion descriptors} For a homogeneous nonmagnetic medium the conventional relations are $n^2=1+\chi$, $v_p/c=1/\mathrm{Re}(n)$ and $v_g/c=[\mathrm{Re}(n)+\omega\partial_\omega\mathrm{Re}(n)]^{-1}$ where a propagation interpretation is appropriate. In the FDTD calculation we evaluate the complex hotspot field $Q=E_y^{\rm loc}$ in the exported monitor units and the normalized response $\chi_{\rm loc}$, constructed from $Q$ with the scan-specific reference amplitude. The index proxy and reciprocal descriptors are
\begin{align}
 n_{\rm loc}&=\sqrt{\chi_{\rm loc}},\label{eq:neff}\\
 D_p&=1/n_{\rm loc},\label{eq:vp}\\
 D_g&=[n_{\rm loc}-\lambda\partial_\lambda n_{\rm loc}]^{-1}.\label{eq:vg}
\end{align}
We evaluate the square root on its principal branch. These quantities describe the spectrum of the field at the monitor position. Their definition requires no effective-medium homogenization. In particular, a negative-real-axis crossing of $\chi_{\rm loc}$ may produce a square-root branch discontinuity. The derivative is sensitive to the spectral sampling near this crossing. A physical propagation delay can be obtained from the phase of a specified transmission channel, $\tau_y=\partial_\omega\arg(t_{yy}+R e^{-i\phi}t_{yx})$, for fixed $R$ and $\phi$. The single-dimer calculations below resolve the local field; determining a device delay would require transmission retrieval or finite-pulse propagation.

\section{Numerical Methodology}
\label{sec:method}

Full-wave 3D electromagnetic simulations were performed using Ansys Lumerical FDTD. The coplanar monolayer graphene ellipses were represented by a thin, diagonally anisotropic effective film using the \emph{C (graphene) -- Falkovsky (mid-IR)} dispersive permittivity model~\cite{falkovsky2007,falkovsky2007a,hanson2008}. The material model includes intraband and interband contributions, $\sigma=\sigma_{\rm intra}+\sigma_{\rm inter}$. In the Pauli-blocked limit ($\hbar\omega<2\mu_c$, sufficiently far from the threshold), the intraband response is dominant. Its Drude contribution is~\cite{falkovsky2007a}:
\begin{multline}
    \sigma_{\mathrm{intra}}(\omega, \mu_c) = \frac{i e^2 k_B T}{\pi \hbar^2 (\omega + i\tau^{-1})} \\
    \times \left[\frac{\mu_c}{k_B T} + 2\ln\!\left(e^{-\mu_c/k_B T} + 1\right)\right],
    \label{eq:falkovsky_sigma}
\end{multline}
where $e$ is the elementary charge, $k_B$ is the Boltzmann constant, $T = 300~\mathrm{K}$ is the temperature, and $\tau^{-1} = e v_F^2 / (\mu \mu_c)$ is the phenomenological electron scattering rate defined by the Fermi velocity $v_F = 1.0 \times 10^6~\mathrm{m/s}$ and carrier mobility $\mu = 1.0~\mathrm{m^2/(V\cdot s)}$ ($10^4~\mathrm{cm^2/(V\cdot s)}$)~\cite{geim2009,grigorenko2012,low2014}. For $\mu_c \gg k_B T$ ($k_B T \approx 25.8~\mathrm{meV}$ at $300~\mathrm{K}$), Eq.~\eqref{eq:falkovsky_sigma} reduces to $\sigma_{\mathrm{intra}} \propto \mu_c / (\omega + i\tau^{-1})$, yielding the characteristic Dirac plasmon scaling $f_{\mathrm{LSPR}} \propto \sqrt{\mu_c}$ implemented in Lumerical's volumetric permittivity tensor ($\varepsilon_{xx} = \varepsilon_{yy}$, $\varepsilon_{zz} = \varepsilon_r = 2.5$, effective thickness $\Delta = 1~\mathrm{nm}$). In the FDTD material database, the chemical potential parameter is specified in Joules (e.g., $\mu_c = 0.50~\mathrm{eV} \leftrightarrow 8.0109 \times 10^{-20}~\mathrm{J}$).

\begin{table}[htbp]
\centering
\caption{Geometric and 3D FDTD simulation parameters of the $\mathrm{SiO}_2$-supported graphene nanoellipse system.}
\label{tab:params}
\footnotesize
\setlength{\tabcolsep}{1.8pt}
\begin{tabular}{@{}lcc@{}}
\toprule
Parameter & Symbol & Value \\
\midrule
Effective thickness (model) & $\Delta$ & $1~\mathrm{nm}$ \\
Mesh $z$-span (single/dimer) & $t_z$ & $1~\mathrm{nm}$ / $2~\mathrm{nm}$ \\
Background permittivity & $\varepsilon_r$ & $2.5$ \\
Fermi velocity & $v_F$ & $1.0 \times 10^6~\mathrm{m/s}$ \\
Carrier mobility & $\mu$ & $1.0~\mathrm{m^2/(V\cdot s)}$ \\
Temperature & $T$ & $300~\mathrm{K}$ \\
Chemical potential sweep & $\mu_c$ & $0.10,\ 0.25,\ 0.50~\mathrm{eV}$ \\
Substrate material & --- & $\mathrm{SiO}_2$ (Palik, $400~\mathrm{nm}$) \\
Minor semi-axis & $r_1$ & $10~\mathrm{nm}$ \\
Major semi-axis sweep & $r_2$ & $40,\ 50,\ 60~\mathrm{nm}$ \\
Coupled dimer semi-axes & $(r_1, r_2)$ & $(10,\ 40)~\mathrm{nm}$ \\
Tip-to-origin gap & $d_{\mathrm{gap}}$ & $15~\mathrm{nm}$ \\
Source height (amp. / phase) & $z_0$ & $500~\mathrm{nm}$ / $100~\mathrm{nm}$ \\
Amplitude ratio sweep & $E_x/E_y$ & $1,\ 10,\ 50,\ 100$ \\
Relative phase sweep & $\phi$ & $0,\ \pi/6,\ \pi/4,\ \pi/3,\ \pi/2$ \\
\bottomrule
\end{tabular}
\end{table}

In the substrate-supported FDTD models, the graphene nanoellipses rest on a $300~\mathrm{nm} \times 300~\mathrm{nm} \times 400~\mathrm{nm}$ silicon dioxide ($\mathrm{SiO}_2$, Palik optical constants) dielectric block ($z \in [-400, -0.5]~\mathrm{nm}$ for the single ellipse and $z \in [-400, 0]~\mathrm{nm}$ for the coupled dimer). The $\mathrm{SiO}_2$ substrate screens the graphene charge response and redshifts the LSPR relative to a suspended resonator. It also represents the standard gate oxide on doped silicon wafers that enables electrostatic modulation of the carrier density $n_s \propto V_g$ and hence the chemical potential $\mu_c = \hbar v_F \sqrt{\pi n_s}$~\cite{liu2011,ju2011,fei2012,chen2012,yan2012}. The simulation parameters are listed in Table~\ref{tab:params}.

We use perfectly matched layer (PML) boundaries in both sets of simulations.

A single $x$-aligned graphene nanoellipse ($r_1 = 10~\mathrm{nm}$, $r_2 = 40~\mathrm{nm}$, effective thickness $\Delta = 1~\mathrm{nm}$) was excited by a broadband ($1.0\text{--}10.0~\mu\mathrm{m}$) $x$-polarized plane-wave source. Keeping the source-to-resonator and near-field monitor configuration fixed, a time monitor recorded the resonance spectrum across $\mu_c \in \{0.10, 0.25, 0.50\}~\mathrm{eV}$ on the $\mathrm{SiO}_2$ substrate (with $r_2 = 40~\mathrm{nm}$ fixed), alongside a freestanding passive geometric sweep across $r_2 \in \{40, 50, 60\}~\mathrm{nm}$ (with $\mu_c = 0.50~\mathrm{eV}$ fixed).

Two identical nanoellipses ($r_1 = 10~\mathrm{nm}$, $r_2 = 40~\mathrm{nm}$, mesh-region span $t_z = 2~\mathrm{nm}$ and effective film thickness $\Delta = 1~\mathrm{nm}$ and $\mu_c = 0.50~\mathrm{eV}$, centered at $(55, 0)~\mathrm{nm}$ and $(0, 55)~\mathrm{nm}$ so $d_{\mathrm{gap}} = 15~\mathrm{nm}$) were positioned orthogonally on the $\mathrm{SiO}_2$ substrate. Orthogonal $x$-polarized control ($E_x$) and $y$-polarized probe ($E_y = 1$) plane waves were injected from above the dimer, and the complex probe-polarized spectrum $E_y(\lambda)$ was collected at the central hotspot via a point time monitor (whose spatial field localization at the junction was confirmed with a $10~\mathrm{nm} \times 10~\mathrm{nm}$ 2D profile monitor). The source-to-dimer distance $z_0$ was $500~\mathrm{nm}$ for the amplitude sweep and $100~\mathrm{nm}$ for the phase sweep.

The postprocessing uses reference amplitudes $A=1$ (amplitude scan) and $A=50$ (phase scan), with $\chi_{\rm loc}=Q/[A\exp(i2\pi z_0/\lambda)]$. Both $z_0$ and $\lambda$ are expressed in nm. For both scans we evaluate the wavelength derivative according to Eq.~\eqref{eq:vg}. The field panels show $Q$ directly, while the index panels show the square root of the phase-corrected normalized field. The different reference amplitudes and source positions preclude an absolute comparison between scans. We use the incident plane-wave phase factor given above; the incident field has not been calibrated independently.

\section{Results and Discussion}
\label{sec:results}

\subsection{Electrostatic Chemical Potential and Geometric Tunability}
\label{subsec:size_mu}

\begin{figure}[htbp]
    \centering
    \includegraphics[width=0.86\textwidth]{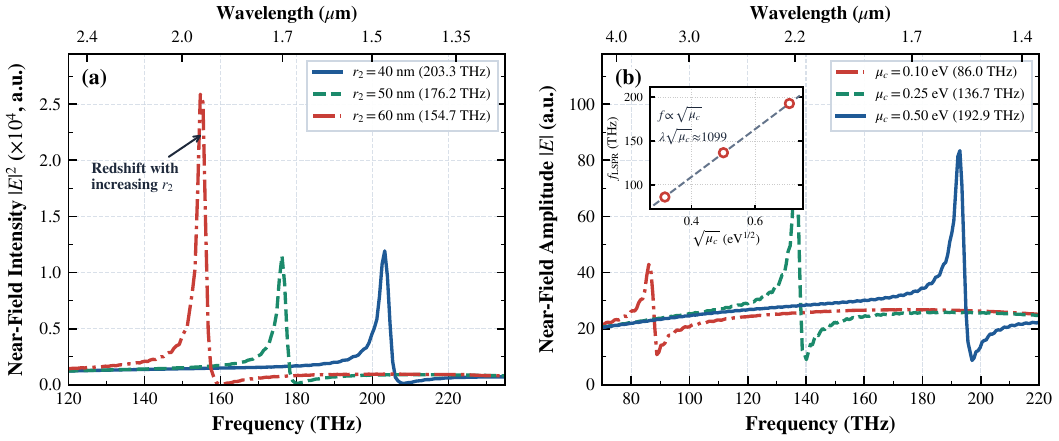}
    \caption{Single-resonator localized surface plasmon resonance (LSPR) tuning of a graphene nanoellipse plotted versus frequency (bottom axis) and wavelength (top axis). (a) Passive geometric size dependence (freestanding reference): normalized near-field intensity ($|E|^2$) spectra for major semi-axes $r_2 = 40$, $50$, and $60~\mathrm{nm}$ at fixed minor semi-axis $r_1 = 10~\mathrm{nm}$ and $\mu_c = 0.50~\mathrm{eV}$, showing a monotonic redshift from $203.3~\mathrm{THz}$ ($1474.9~\mathrm{nm}$) to $154.7~\mathrm{THz}$ ($1937.9~\mathrm{nm}$). (b) Electrical control via chemical potential tuning on the $\mathrm{SiO}_2$ substrate: near-field amplitude spectra for $\mu_c = 0.10$, $0.25$, and $0.50~\mathrm{eV}$ at fixed geometry ($r_1 = 10~\mathrm{nm}$, $r_2 = 40~\mathrm{nm}$), demonstrating broadband blueshifting from $86.0~\mathrm{THz}$ ($3485.1~\mathrm{nm}$) to $192.9~\mathrm{THz}$ ($1554.5~\mathrm{nm}$). The inset plots $f_{\mathrm{LSPR}}$ against $\sqrt{\mu_c}$, verifying Dirac-plasmon scaling $f_{\mathrm{LSPR}} \propto \sqrt{\mu_c}$ ($\lambda_{\mathrm{LSPR}}\sqrt{\mu_c} \approx 1099~\mathrm{nm\cdot eV^{1/2}}$).}
    \label{fig:size_mu}
\end{figure}

We first compare the effect of ellipse size with electrical tuning of the isolated resonator on $\mathrm{SiO}_2$. Figure~\ref{fig:size_mu}(a) shows the normalized near-field spectral intensity $|E|^2$ of a freestanding isolated graphene nanoellipse with fixed minor semi-axis $r_1 = 10~\mathrm{nm}$ and $\mu_c = 0.50~\mathrm{eV}$ as the polarization-aligned major semi-axis $r_2$ increases from $40~\mathrm{nm}$ to $50~\mathrm{nm}$ and $60~\mathrm{nm}$. Each spectrum exhibits an asymmetric Fano-like resonance consistent with interference between the narrow dipolar graphene plasmon mode and the broadband excitation background at the near-field monitor.

As $r_2$ grows from $40~\mathrm{nm}$ to $50~\mathrm{nm}$ and $60~\mathrm{nm}$, the LSPR redshifts monotonically from $\lambda_{\mathrm{LSPR}} = 1474.9~\mathrm{nm}$ ($203.26~\mathrm{THz}$, $\mathrm{FWHM} \approx 15.2~\mathrm{nm}$) to $1701.4~\mathrm{nm}$ ($176.21~\mathrm{THz}$, $\mathrm{FWHM} \approx 20.2~\mathrm{nm}$) and $1937.9~\mathrm{nm}$ ($154.70~\mathrm{THz}$, $\mathrm{FWHM} \approx 25.9~\mathrm{nm}$), yielding an average geometric shift of $\Delta\lambda/\Delta r_2 \approx 23.2~\mathrm{nm/nm}$ ($\Delta f = -48.6~\mathrm{THz}$). This scaling agrees with the electrostatic dispersion of localized Dirac plasmons, $\omega_{\mathrm{LSPR}} \propto \sqrt{\mu_c / (\varepsilon_{\mathrm{eff}} L)}$, where increasing the effective dipole length $L = 2r_2$ weakens the Coulomb restoring force~\cite{koppens2011,brar2013}. Peak intensity also increases from $1.19 \times 10^4~\mathrm{a.u.}$ ($40~\mathrm{nm}$) to $2.59 \times 10^4~\mathrm{a.u.}$ ($60~\mathrm{nm}$) due to the larger dipole moment. By contrast, preliminary sweeps varying only the transverse minor semi-axis $r_1$ ($15\text{--}30~\mathrm{nm}$) at fixed $r_2 = 40~\mathrm{nm}$ did not exhibit a monotonic trend because the dipolar mode oscillates predominantly along the polarization-aligned major axis. The compact $(r_1, r_2) = (10, 40)~\mathrm{nm}$ geometry was therefore chosen as the baseline resonator.

Unlike the ellipse dimensions, the chemical potential on $\mathrm{SiO}_2$ can be varied after fabrication. Figure~\ref{fig:size_mu}(b) presents the near-field amplitude spectra of the fixed $(10, 40)~\mathrm{nm}$ graphene nanoellipse on the $\mathrm{SiO}_2$ substrate for $\mu_c = 0.10$, $0.25$, and $0.50~\mathrm{eV}$~\cite{ju2011,fei2012,yan2012,kim2012}. Increasing $\mu_c$ raises the Drude carrier weight in Eq.~\eqref{eq:falkovsky_sigma}, stiffening the plasmon restoring force and blueshifting the LSPR across the mid- to short-wave infrared. As listed in Table~\ref{tab:mu_tuning}, $\lambda_{\mathrm{LSPR}}$ shifts continuously from $3485.1~\mathrm{nm}$ ($86.02~\mathrm{THz}$) at $0.10~\mathrm{eV}$ to $2193.6~\mathrm{nm}$ ($136.67~\mathrm{THz}$) at $0.25~\mathrm{eV}$ and $1554.5~\mathrm{nm}$ ($192.86~\mathrm{THz}$) at $0.50~\mathrm{eV}$, covering $\Delta\lambda = 1930.6~\mathrm{nm}$ ($\Delta f = 106.83~\mathrm{THz}$). Adding the $\mathrm{SiO}_2$ substrate dielectric screening redshifts the baseline $(10, 40)~\mathrm{nm}$, $\mu_c = 0.50~\mathrm{eV}$ resonance by $\sim 5.4\%$ in wavelength relative to the freestanding resonator (a $5.1\%$ decrease in frequency) ($1474.9~\mathrm{nm} \to 1554.5~\mathrm{nm}$, $203.26~\mathrm{THz} \to 192.86~\mathrm{THz}$). The peak near-field amplitude nearly doubles from $42.9~\mathrm{a.u.}$ to $83.4~\mathrm{a.u.}$ due to the enhanced Drude weight and lower scattering rate $\tau^{-1} \propto \mu_c^{-1}$~\cite{yan2013,low2014}. Plotting $f_{\mathrm{LSPR}}$ against $\sqrt{\mu_c}$ yields a linear slope of $272.8~\mathrm{THz\cdot eV^{-1/2}}$ (inset of Fig.~\ref{fig:size_mu}(b)), equivalently $\lambda_{\mathrm{LSPR}}\sqrt{\mu_c} = 1099.4 \pm 2.6~\mathrm{nm\cdot eV^{1/2}}$, consistent with Dirac-fermion plasmon dispersion in the $\mathrm{SiO}_2$-supported nanoellipse. Electrical tuning spans $106.8~\mathrm{THz}$, about $2.20$ times the $48.6~\mathrm{THz}$ geometric range, without altering the ellipse dimensions. The geometric reference is freestanding, so this comparison includes the difference in dielectric screening.

\begin{table}[tbp]
\centering
\caption{Quantitative summary of single-resonator electrical tuning on $\mathrm{SiO}_2$ ($r_1 = 10~\mathrm{nm}$, $r_2 = 40~\mathrm{nm}$), verifying Dirac-plasmon scaling $\lambda_{\mathrm{LSPR}}\sqrt{\mu_c}$ and $f_{\mathrm{LSPR}}/\sqrt{\mu_c}$.}
\label{tab:mu_tuning}
\footnotesize
\setlength{\tabcolsep}{3.5pt}
\begin{tabular}{@{}ccccc@{}}
\toprule
$\mu_c$ & $\lambda_{\mathrm{LSPR}}$ & $f_{\mathrm{LSPR}}$ & Peak $|E|$ & $\lambda_{\mathrm{LSPR}}\sqrt{\mu_c}$ \\
(eV) & (nm) & (THz) & (a.u.) & ($\mathrm{nm\cdot eV^{1/2}}$) \\
\midrule
0.10 & 3485.1 & 86.02  & 42.9 & 1102.1 \\
0.25 & 2193.6 & 136.67 & 78.8 & 1096.8 \\
0.50 & 1554.5 & 192.86 & 83.4 & 1099.2 \\
\bottomrule
\end{tabular}
\end{table}

The photon energies at the three supported-resonator peaks are approximately $0.356$, $0.565$, and $0.798~\mathrm{eV}$, respectively. The first two exceed $2\mu_c$, so the observed square-root trend does not establish that interband absorption is negligible. At fixed mobility the adopted scattering model gives $\tau=0.10$, $0.25$, and $0.50~\mathrm{ps}$, respectively. The supported isolated peak at $192.86~\mathrm{THz}$ and driven dimer peak at $125.76~\mathrm{THz}$ differ by $34.8\%$. Since these peaks refer to different local observables, extracting a hybrid-mode splitting would require identifying the corresponding eigenfrequencies.

\subsection{Amplitude Dependence of the Local Field and Dispersion}
\label{subsec:amp}

In the coupled L-shaped dimer on $\mathrm{SiO}_2$ ($r_1 = 10~\mathrm{nm}$, $r_2 = 40~\mathrm{nm}$, $d_{\mathrm{gap}} = 15~\mathrm{nm}$), the coherently driven hotspot response lies in the $2.35\text{--}2.50~\mu\mathrm{m}$ ($120\text{--}128~\mathrm{THz}$) short-wave infrared band. In the amplitude scan, the $y$-polarized probe field is held fixed ($E_y = 1$) at constant relative phase $\phi = \pi/2$, while the orthogonal $x$-polarized control ratio is swept across $E_x/E_y = 1, 10, 50,$ and $100$.

\begin{figure}[htbp]
    \centering
    \includegraphics[width=0.86\textwidth]{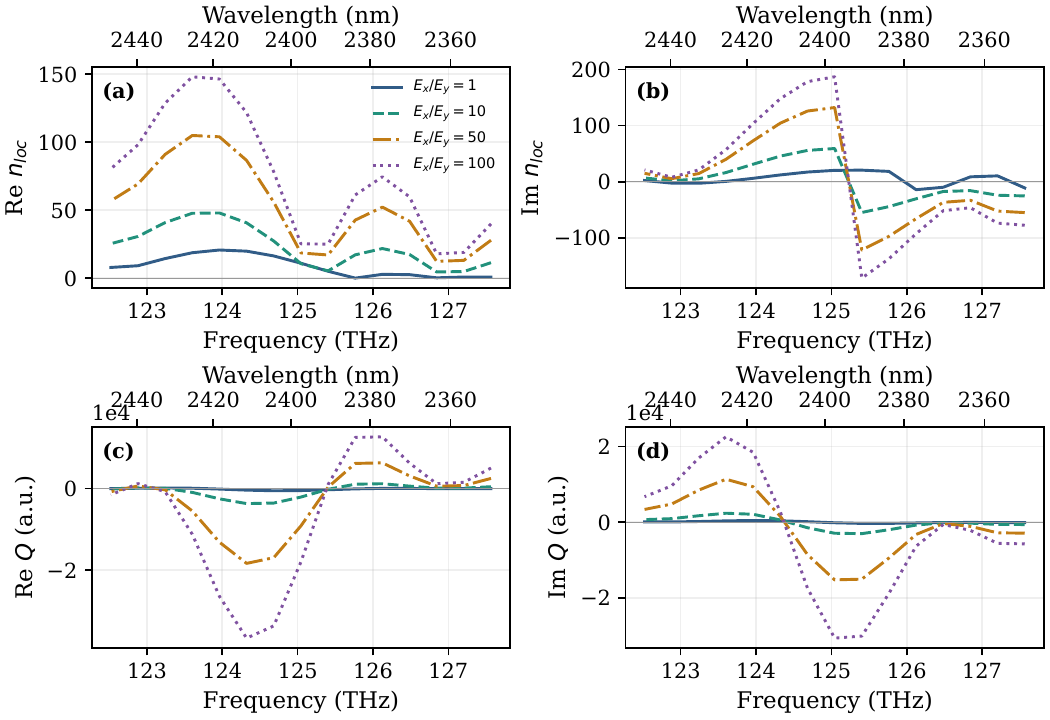}
    \caption{Amplitude control at $\phi=\pi/2$. (a,b) Real and imaginary parts of the phase-corrected local index proxy $n_{\rm loc}$. (c,d) Real and imaginary parts of the complex hotspot field $Q$. Lines connect the spectral samples.}
    \label{fig:amp_index}
\end{figure}

Figure~\ref{fig:amp_index} displays the local index proxy and the complex hotspot field. Increasing $E_x/E_y$ from $1$ to $100$ raises the sampled maximum of $\mathrm{Re}(n_{\rm loc})$ from $20.74$ to $148.11$, a factor of $7.14$. For ratios $10$, $50$, and $100$, the maxima are $47.97$, $104.95$, and $148.11$, respectively, at $2418.41$, $2425.46$, and $2425.46$ nm. The high-drive peak is thus nearly stationary within one spectral interval. The ratios $104.95/47.97=2.19$ and $148.11/47.97=3.09$ approach $\sqrt{5}$ and $\sqrt{10}$, consistent with the square-root transformation of a nearly linear field response.

The imaginary component of the principal square root changes sign near $2394$ nm for $E_x/E_y\geq10$. At this transition, the phase-normalized complex field $\chi_{\rm loc}$ crosses its negative real axis. The resulting discontinuity in $\mathrm{Im}(n_{\rm loc})$ is a square-root branch transition; loss compensation would require a separate power calculation. The raw field exhibits nearly linear scaling: the negative trough of $\mathrm{Re}(Q)$ at $2411.4$ nm grows by $9.93\times$ from $R=10$ to $100$, while its positive peak at $2377.0$ nm grows by $10.7\times$.

The trough thus grows to within $0.7\%$ of the tenfold increase expected for a purely cross-polarized response. In a linear Maxwell calculation the monitor field has the form $Q=Q_y+R e^{-i\phi}Q_x$ at fixed geometry, source position and material parameters. The cross-polarized term therefore dominates at large $R$. At $R=100$ the control carries $10^4$ times the probe power; the enhancement quoted here is relative to the fixed probe input.

\begin{figure}[htbp]
    \centering
    \includegraphics[width=0.86\textwidth]{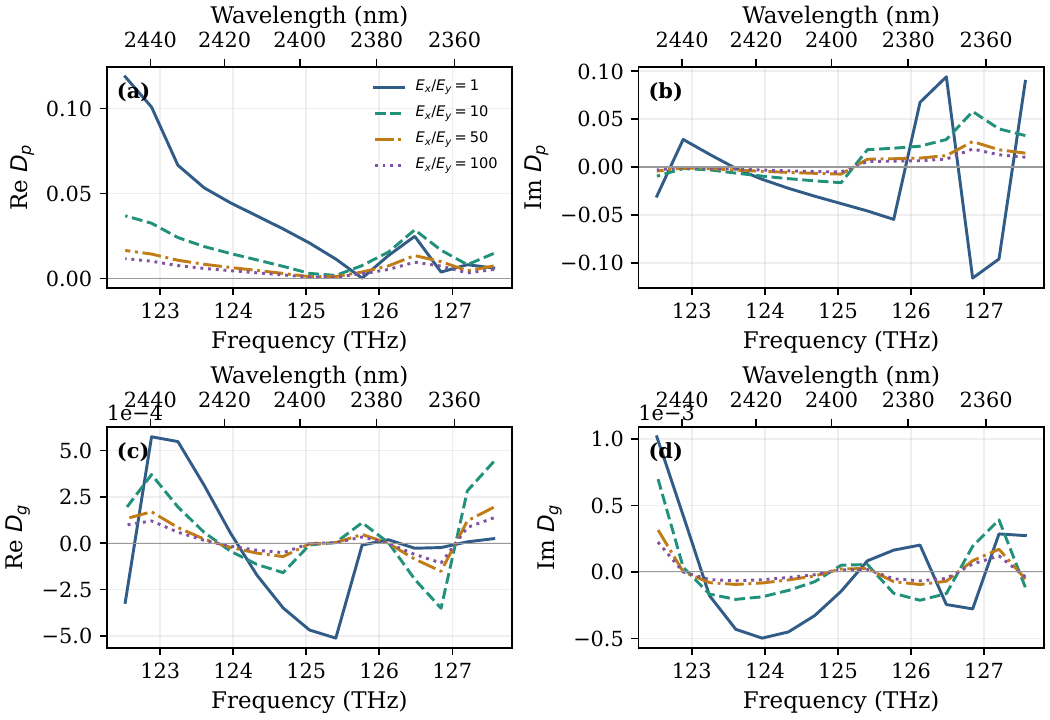}
    \caption{Amplitude dependence of the reciprocal descriptors $D_p$ and $D_g$, defined in Eqs.~\eqref{eq:vp} and~\eqref{eq:vg}. Both quantities are evaluated from the local monitor spectrum.}
    \label{fig:amp_vel}
\end{figure}

Figure~\ref{fig:amp_vel} shows the reciprocal descriptors. The sampled maxima of $\mathrm{Re}(D_g)$ for $R=1,10,50,100$ are $5.74\times10^{-4}$, $4.40\times10^{-4}$, $1.93\times10^{-4}$, and $1.36\times10^{-4}$, respectively. This trend reflects the growth of the square-root response and its spectral derivative. The sensitivity of this derivative to the square-root branch, discussed in Sec.~\ref{sec:model}, is particularly relevant when interpreting the local dispersion.

\begin{table}[!t]
\centering
\caption{Summary of quantitative 3D FDTD tuning benchmarks across the electrical, geometric, amplitude, and phase control channels in the $\mathrm{SiO}_2$-supported graphene nanoellipse system.}
\label{tab:summary}
\small
\setlength{\tabcolsep}{3pt}
\begin{tabular}{@{}p{0.25\textwidth}p{0.18\textwidth}p{0.26\textwidth}p{0.25\textwidth}@{}}
\toprule
Control Channel & Parameter Sweep & $\lambda$ (nm) [$f$ (THz)] & Key Modulation Metric \\
\midrule
Chemical potential ($\mu_c$, $\mathrm{SiO}_2$ ellipse) & $0.10 \to 0.50~\mathrm{eV}$ & $3485.1 \to 1554.5$ \newline [$86.0 \to 192.9$] & $\Delta f = +106.8~\mathrm{THz}$ \newline ($f_{\mathrm{LSPR}} \propto \sqrt{\mu_c}$) \\
Major semi-axis ($r_2$, freestanding ellipse) & $40 \to 60~\mathrm{nm}$ & $1474.9 \to 1937.9$ \newline [$203.3 \to 154.7$] & $\Delta f = -48.6~\mathrm{THz}$ \newline (passive redshift) \\
Amplitude ratio ($E_x/E_y$, $\mathrm{SiO}_2$ dimer) & $1 \to 100$ \newline ($\phi = \pi/2$) & Peak: $2425.5$ [$123.6$] & $7.14\times$ band-maximum increase \\
Relative phase ($\phi$, $\mathrm{SiO}_2$ dimer) & $0 \to \pi/2$ \newline ($E_x/E_y = 50$) & Dip: $2419.6 \to 2440.4$ \newline [$123.9 \to 122.9$] & $\Delta\lambda = +20.7~\mathrm{nm}$; \newline $10.9\%$ $|\mathrm{Re}[Q]_{\min}|$ var. \\
\bottomrule
\end{tabular}
\end{table}

\subsection{Phase-Controlled Spectral Tuning and Dispersion Shaping}
\label{subsec:phase}

To examine the effect of phase at constant drive amplitude, we fix the control-to-probe ratio at $E_x/E_y = 50$ and sweep the relative phase $\phi$ across $0, \pi/6, \pi/4, \pi/3,$ and $\pi/2$ over the $2400\text{--}2500~\mathrm{nm}$ ($120\text{--}125~\mathrm{THz}$) window, following the control-amplitude normalization convention of Ref.~\cite{ozturk2026}.

\begin{figure}[htbp]
    \centering
    \includegraphics[width=0.86\textwidth]{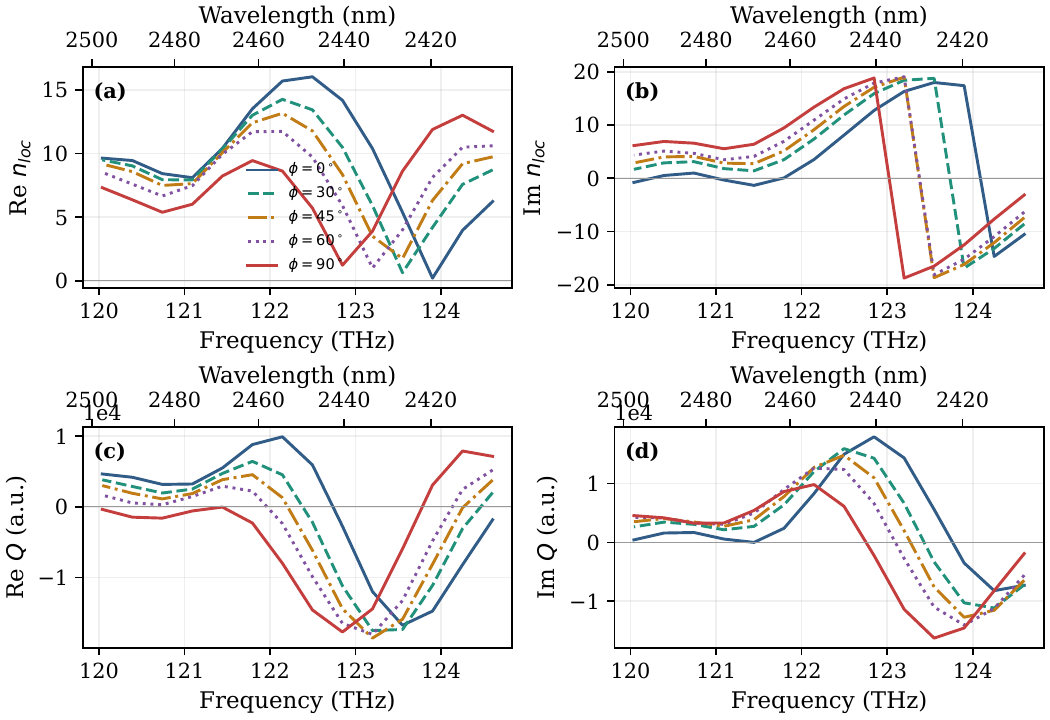}
    \caption{Phase control at $E_x/E_y=50$. (a,b) Phase-corrected local index proxy; (c,d) complex hotspot field. The sampled real-index dip shifts by $20.7$ nm across the phase sweep.}
    \label{fig:phase_index}
\end{figure}

As shown in Fig.~\ref{fig:phase_index} and Table~\ref{tab:phase_tuning}, the sampled minimum of $\mathrm{Re}(n_{\rm loc})$ shifts from $2419.64$ to $2440.38$ nm as $\phi$ increases from $0$ to $\pi/2$, a displacement of $20.74$ nm ($-1.05$ THz). The band maxima evolve from $16.03$ through $14.26$, $13.16$, and $11.74$ to $13.01$. The imaginary component changes sign near the dip through the principal-branch transition discussed above.

\begin{table}[tbp]
\centering
\caption{Phase-controlled spectral shift of characteristic resonance features in the coupled graphene dimer on $\mathrm{SiO}_2$ ($E_x/E_y = 50$).}
\label{tab:phase_tuning}
\footnotesize
\setlength{\tabcolsep}{3.5pt}
\begin{tabular}{@{}ccccc@{}}
\toprule
$\phi$ & Dip & Branch jump & Peak $\lambda$ & Peak $\mathrm{Re}(n_{\rm loc})$ \\
(rad) & (nm) & (nm) & (nm) & \\
\midrule
$0$ & 2419.64 & 2415.93 & 2447.37 & 16.03 \\
$\pi/6$ & 2426.51 & 2422.89 & 2454.40 & 14.26 \\
$\pi/4$ & 2426.51 & 2429.94 & 2454.40 & 13.16 \\
$\pi/3$ & 2433.42 & 2429.88 & 2454.40 & 11.74 \\
$\pi/2$ & 2440.38 & 2436.89 & 2412.80 & 13.01 \\
\bottomrule
\end{tabular}
\end{table}

In the raw-field plots (Figs.~\ref{fig:phase_index}(c) and~\ref{fig:phase_index}(d)), the trough of $\mathrm{Re}[Q]$ shifts from $2426.5~\mathrm{nm}$ to $2440.4~\mathrm{nm}$ while its magnitude varies by only $10.9\%$ ($1.67 \times 10^4$ to $1.85 \times 10^4~\mathrm{a.u.}$) across the full $\pi/2$ phase sweep. Thus the phase shifts the spectral features with a comparatively small change in trough magnitude; amplitude and phase control are not strictly independent. Meanwhile, the short-wavelength zero crossing of $\mathrm{Re}[Q]$ shifts steadily from $2408.7~\mathrm{nm}$ ($\phi = \pi/6$) to $2422.0~\mathrm{nm}$ ($\phi = \pi/2$), and the zero crossing of $\mathrm{Im}[Q]$ moves across $2423\text{--}2442~\mathrm{nm}$, illustrating phase-tunable local field control in graphene at infrared frequencies~\cite{ozturk2026a}.

\begin{figure}[htbp]
    \centering
    \includegraphics[width=0.86\textwidth]{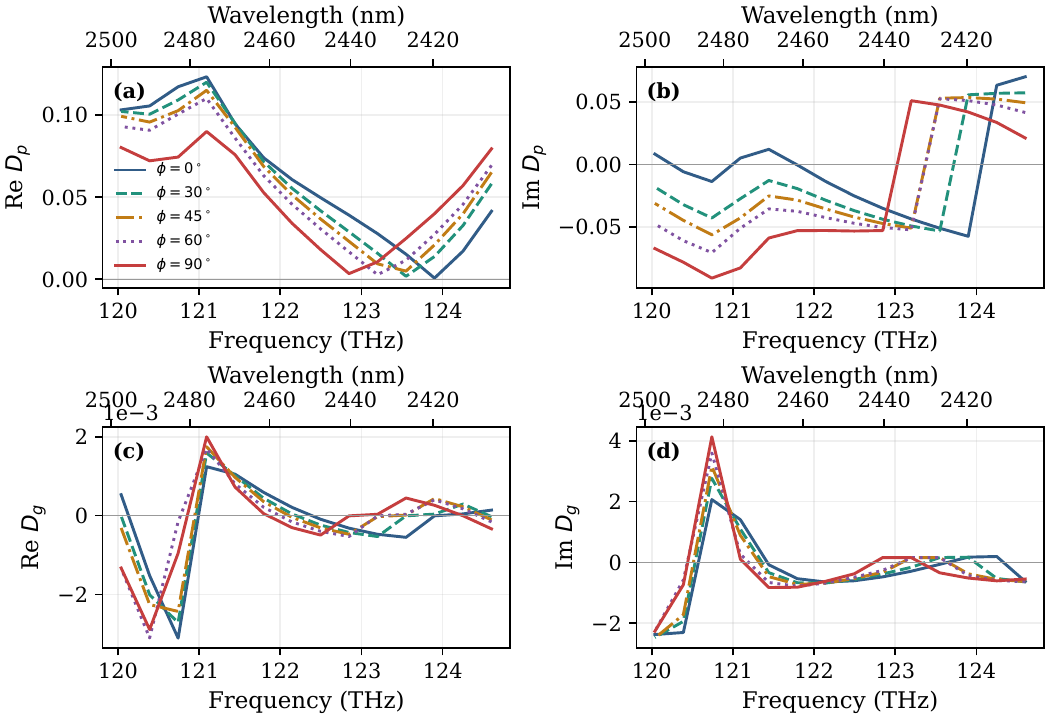}
    \caption{Phase dependence of the reciprocal dispersion descriptors at $E_x/E_y=50$. The same wavelength derivative convention is used as in Fig.~\ref{fig:amp_vel}. Values near square-root branch changes are sensitive to spectral sampling.}
    \label{fig:phase_vel}
\end{figure}

Figure~\ref{fig:phase_vel} shows the phase dependence of $D_p$ and $D_g$. At $\phi=\pi/2$, the sampled extrema of $\mathrm{Re}(D_g)$ are $-2.89\times10^{-3}$ and $2.00\times10^{-3}$. The change in sign reflects the spectral variation of the complex local response defined in Sec.~\ref{sec:model}.

The dip shift of $1.05$ THz is approximately $0.85\%$ of the initial frequency, while the raw-field trough magnitude varies by $10.9\%$. Equation~\eqref{eq:chi} accounts for this behavior through rotation of the cross-polarized contribution at fixed poles. The sampling interval near $2.4~\mu$m is approximately $7$ nm, so the dip moves by about three sampling intervals. The branch-transition locations in Table~\ref{tab:phase_tuning} are obtained by linear interpolation between samples on opposite sides of the branch discontinuity. Numerical derivatives near the branch transition are sampling dependent.

\subsection{Electrical and Optical Tuning: Comparison and Fabrication}
\label{subsec:discussion}

Table~\ref{tab:summary} compares the geometric, electrical and coherent optical scans. The major semi-axis sets the nominal spectral band during fabrication, and the chemical potential permits subsequent adjustment without changing the geometry. At a selected chemical potential, the control amplitude changes both components of the local response and its reciprocal dispersion descriptors, while the relative phase redistributes the spectral weight. These optical adjustments use the same dimer geometry.

Fabrication of the dimer introduces additional sources of damping. While $\mathrm{SiO}_2$ serves as a standard back-gate dielectric on a doped Si wafer, substrate surface optical-phonon coupling can broaden plasmon linewidths, and sub-$100~\mathrm{nm}$ lithographic patterning can introduce edge roughness that reduces effective carrier mobility relative to the idealized $\mu = 1.0~\mathrm{m^2/(V\cdot s)}$ assumed in the Falkovsky model~\cite{yan2013,garciadeabajo2014}. Hexagonal boron nitride (hBN) encapsulation on $\mathrm{SiO}_2$/Si substrates and optimized electron-beam lithography can reduce these sources of damping while retaining electrostatic gate control. The damping rate in a fabricated device will determine its linewidth, coherent response and spectral contrast.

\section{Conclusion}
\label{sec:conclusion}

Our calculations show how the electrical tunability of graphene plasmons can be combined with interference between two coherently driven, orthogonal nanoellipses. The supported isolated resonator exhibits a $106.8~\mathrm{THz}$ tuning range. Once the chemical potential is selected, increasing the control amplitude enhances the local response, with a $7.14\times$ increase in the sampled maximum of $\mathrm{Re}(n_{\rm loc})$. The relative phase shifts the dip by $20.7~\mathrm{nm}$ while producing a comparatively small change in the magnitude of the field trough. The coupled-oscillator model attributes these effects to the interference of the direct and cross-polarized excitation paths. In infrared modulators and metasurfaces, this combination would allow the operating band to be selected electrically and the local optical response to be adjusted through coherent excitation. The local dispersion spectra identify the frequency regions of rapid field variation; quantitative device delays require the transmission-phase calculation described in Sec.~\ref{sec:model}.

\section*{Acknowledgements}
E.O., M.E.T. and R.S. acknowledge support from T\"UB\.ITAK 1001 Project No. 123F156.


\FloatBarrier
\bibliographystyle{iopart-num}

\providecommand{\newblock}{}

\end{document}